\documentclass[conference]{IEEEtran}
\IEEEoverridecommandlockouts
\usepackage[T1]{fontenc}
\usepackage{cite}
\usepackage{amsmath,amssymb,amsfonts}
\usepackage{algorithmic}
\usepackage{graphicx}
\usepackage{textcomp}
\usepackage{xcolor}
\usepackage{booktabs}
\usepackage{tabularx}
\usepackage[hidelinks]{hyperref}
\graphicspath{{figures/}}

\title{Benchmarking Neural Moment Closures for Landau Damping across Physical Conditions}

\author{Xinxu Du$^{1}$, Xiao Wang*$^{1}$, Yangyi Fan$^{1}$, Chengyue Zhao$^{1}$, 
    Wentan Yan$^{2}$, Ge Wang$^{2}$, Jin Tang$^{1}$ \\ 
1. School of Computer Science and Technology, Anhui University, Hefei 230601, China \\ 
2. Xeonova. Ltd, Hefei 230026, China \\ 
\thanks{* Corresponding author: Xiao Wang (xiaowang@ahu.edu.cn)}  
}

\begin{document}
\maketitle

\begin{abstract}
Neural moment closures model kinetic effects without explicitly evolving
the velocity distribution, but their ability to generalize across physical
conditions remains unclear.
We introduce a benchmark for the one-dimensional Vlasov--Poisson system,
built from a dataset of 326 kinetic simulation cases covering variations
in perturbation amplitude, wavenumber, spatial mode composition, and
background velocity distribution.
The benchmark provides common low-order inputs and evaluation metrics
for separate tests of prediction within the single-mode Maxwellian
family and transfer to different physical conditions.
The proposed Analytic-Residual Memory Closure (ARMC) combines the
Hammett--Perkins response with a learned correction based on Fourier
features and continuous-time memory. Physical fields and memory evolve
jointly, and their predicted states at the end of each training window
initialize the next.
On the 32 core test cases completed by both ARMC and the history-based
closure of Burles et al., ARMC achieves a $21.4\%$ reduction in median
full-trajectory field-energy $\log_{10}$-RMSE.
ARMC completes all 36 core and 28 extension trajectories to $T=80$,
whereas some baselines fail to complete the full test set.
In paired training studies, carrying predicted physical fields and
memory between windows lowers full-trajectory field-energy error.
Fixed-weight interventions examine the roles of memory and the learned
correction, as well as sensitivity to the integration step size.
Both the benchmark dataset and source code will be released at
\textcolor{red}{\url{https://github.com/Event-AHU/OpenFusion}}.
\end{abstract}


\section{Introduction}
\label{sec:introduction}

\begin{figure*}[!t]
\centering
\includegraphics[width=\textwidth]{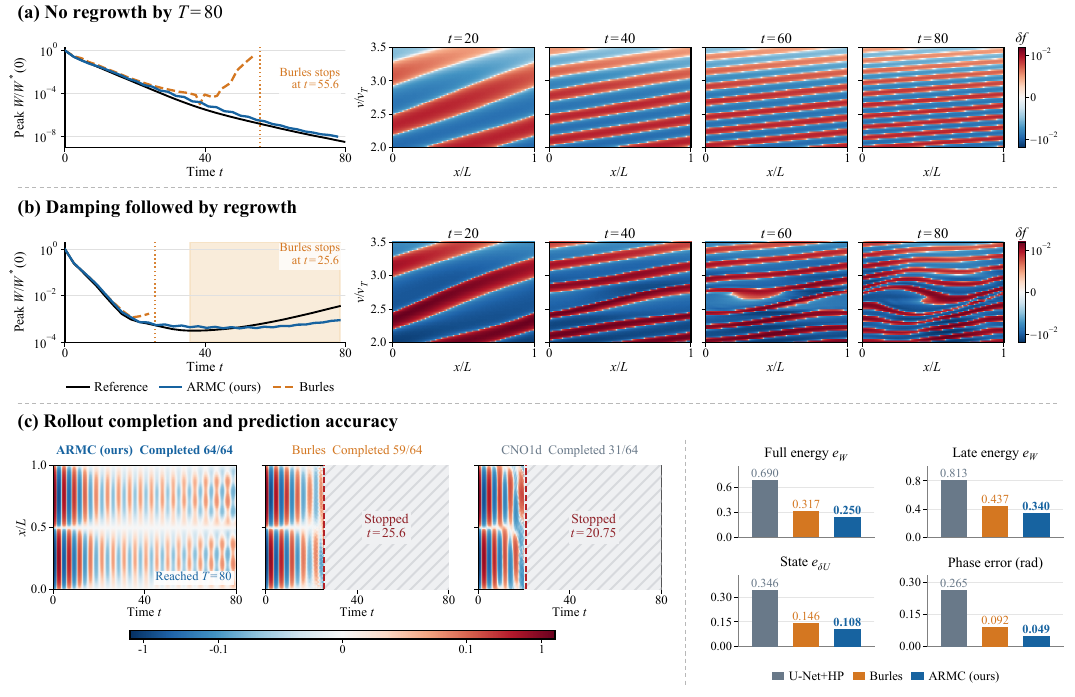}
\caption{Landau damping and closure prediction.
(a,b) Peak field-energy envelopes and reference distribution
perturbations $\delta f=f-\langle f\rangle_x$ at $K=0.50$, with
$\alpha=0.03$ and $0.14$, respectively.
Field energy is normalized by its initial reference value;
shading in (b) marks reference regrowth.
The phase-space snapshots share a symmetric-log color scale.
(c) Left: predicted electric fields for the case in (b),
normalized by the initial reference RMS field.
Hatching marks times after termination; completion counts
cover all 64 test cases.
Right: median errors for U-Net+HP, Burles, and ARMC on the
32 core cases completed by all three methods; lower is better.}
\label{fig:study_overview}
\end{figure*}

Fine-grained plasma simulations resolve particle distributions in position
and velocity space at substantial computational cost. Evolving only
low-order macroscopic quantities, such as density, mean velocity, and
pressure, can substantially reduce this cost but leaves higher-order
information unresolved. Closure relations approximate the effects of
this unresolved information on macroscopic
evolution~\cite{levermore1996moment}.
This work studies such closures through Landau damping, in which
electric-field oscillations decay through interactions with particles,
even when particle collisions are
negligible~\cite{landau1946vibrations}. Under stronger perturbations,
the field may grow again after the initial
decay~\cite{oneil1965collisionless}.
Figure~\ref{fig:study_overview}(a,b) illustrates damping with and
without subsequent regrowth, together with the corresponding
reference phase-space evolution.
Errors can accumulate during long-term prediction as the model
repeatedly uses its own outputs as inputs~\cite{um2020solver}.
The central question is whether a trained closure can continue to make
accurate long-term predictions when the initial perturbation, spatial
structure, or particle velocity distribution changes.

Previous studies have improved closure predictions through analytic
approximations and data-driven methods. The Hammett--Perkins (HP)
closure approximates the linear response through an analytic
relation~\cite{hammett1990fluid}. To describe the more complex evolution
under stronger perturbations, Huang et al.~\cite{huang2025heat} use a
Fourier neural operator to learn the higher-order feedback missing
from the macroscopic equations, recovering nonlinear damping and
field regrowth. Barbour et al.~\cite{barbour2025closure} use reservoir
computing to learn truncated higher-order information and predict
subsequent dynamics with fewer resolved variables.
Burles et al.~\cite{burles2026closure} combine a history window with
a neural operator, train the closure within a differentiable fluid
solver, and evaluate transfer across perturbation amplitudes.

A review of these studies identifies three limitations:
\begin{enumerate}
    \item \textbf{Limited evaluation of generalization across conditions.}
    Burles et al.~\cite{burles2026closure} test transfer across
    perturbation amplitudes while keeping the spatial scale and
    background distribution fixed. These results do not establish
    which conditions the same model can handle, or where its
    performance degrades, when changes extend beyond perturbation
    strength.

    \item \textbf{Lack of common evaluation conditions.}
    For example, Barbour et al.~\cite{barbour2025closure} train on a
    segment of a trajectory and predict the subsequent evolution
    under the same conditions. They do not test whether the trained
    model can be applied to new initial conditions. This evaluates
    a different capability from prediction starting at an unseen
    initial state, making the reported results difficult to
    compare directly.

    \item \textbf{Few independent evaluation cases in some studies.}
    Huang et al.~\cite{huang2025heat}, for example, mainly report
    results for two perturbation amplitudes at a fixed spatial
    scale. These cases are insufficient to characterize the
    distribution of prediction errors and failures across a
    broader range of conditions.
\end{enumerate}

To broaden the physical conditions covered by existing data, this
work introduces a dataset and benchmark for Landau-damping closure
in the one-dimensional Vlasov--Poisson system. A total of 326
simulation records were generated, of which 309 trajectories were
retained after quality screening.
The data cover four types of variation: perturbation amplitude,
spatial scale, spatial mode composition, and background velocity
distribution. Parameter variations test how models adapt to different
perturbation conditions. Combinations of spatial modes test transfer
from single-mode training to more complex initial conditions.
Different velocity backgrounds reveal how predictions vary when
the initial macroscopic states are similar.
Following shared-data evaluation
practices~\cite{takamoto2022pdebench}, the benchmark specifies common
preprocessing procedures, available inputs, data splits, and
evaluation metrics. It assesses both prediction errors and
trajectory completion to evaluate long-term prediction across
physical conditions.

To account for spatial and historical dependencies in long-term
prediction~\cite{hammett1990fluid,gouasmi2017memory}, we propose
Analytic-Residual Memory Closure (ARMC).
The method takes the initial macroscopic fields and spatial scale
as inputs. At each time step, a Fourier neural operator
(FNO)~\cite{li2020fourier} extracts spatial features from the current
state, while continuous-time memory retains information from past
features. The spatial features and memory jointly generate a closure
correction. This correction is added to the HP response and inserted
into the macroscopic equations, allowing the physical fields and
memory to evolve together.
The design retains the baseline response provided by the analytic
closure and uses spatial and historical information to learn the
remaining higher-order feedback. The memory decay rates are learned
during training, allowing the closure to use information from
multiple time scales.
Two physics-guided auxiliary losses, Work and Growth, supervise
energy exchange and changes in field-energy trends, respectively.
These losses guide the model to reproduce energy changes during
field damping and regrowth in addition to matching the macroscopic
states.
Figure~\ref{fig:study_overview}(c) summarizes ARMC's performance:
it completes all 64 test trajectories and achieves lower median
errors than U-Net+HP and Burles on the 32 core cases completed
by all three methods.

The main contributions are as follows:
\begin{itemize}
    \item \textbf{A closure dataset and benchmark covering diverse
    physical conditions.}
    The benchmark provides four types of condition changes and
    common inputs, data splits, and evaluation settings for
    comparing long-term prediction and transfer across conditions.

    \item \textbf{ARMC: an analytic-residual closure with continuous-time memory.}
    ARMC uses spatial features and historical information to learn
    closure corrections and jointly evolves physical fields and
    memory. Training combines the transfer of predicted states
    across successive windows with physics-guided auxiliary
    losses for energy evolution.

    \item \textbf{Extensive method comparisons and design analysis.}
    Experiments assess ARMC's predictions across the test settings,
    evaluate transfer across conditions, and examine how training
    choices and model components affect long-term prediction.
\end{itemize}
\section{Related Work}
\label{sec:related}

\subsection{Physics-Based and Learned Kinetic Closures}
Moment models describe kinetic distributions using a finite set of velocity
moments. Classical closure methods developed by Levermore address
hyperbolicity and entropy~\cite{levermore1996moment}. Landau-fluid models approximate
phase mixing through nonlocal response~\cite{hammett1990fluid,hammett1992phase},
including extensions to magnetohydrodynamics~\cite{snyder1997landau} and more
refined approximations to the plasma response~\cite{hunana2018closures}.
Learned closures have also been studied across physical conditions.
Han et al.~\cite{han2019uniformly}, for example, learn generalized moments
at different Knudsen numbers. For nonlinear Landau damping, Huang et
al.~\cite{huang2025heat} use FNO to learn the heat-flux gradient, Barbour et
al.~\cite{barbour2025closure} use reservoir computing in a Fourier--Hermite
hierarchy, and Burles et al.~\cite{burles2026closure} train a history-window
FNO within a differentiable fluid solver.
ConvMF~\cite{jonnalagadda2025factorization} learns low-rank factorizations
of kinetic distributions. ARMC combines analytic and learned closures by retaining the HP response and learning a correction to the heat-flux gradient.

\subsection{Neural Operators and History-Dependent Dynamics}
Operator learning~\cite{kovachki2023operator} includes
DeepONet~\cite{lu2021deeponet}, FNO~\cite{li2020fourier}, and
CNO~\cite{raonic2023convolutional}. Physics-informed neural
networks~\cite{raissi2019physics} incorporate governing equations through
residual-based losses. Other approaches couple learned corrections directly
to numerical solvers~\cite{kochkov2021accelerated,um2020solver}.
Projection-based reduction methods show that the evolution of resolved
variables can depend on past states through memory
terms~\cite{zwanzig1961memory,mori1965transport,gouasmi2017memory}.
Neural ODEs~\cite{chen2018neural} and state-space
models~\cite{gu2022structured} provide continuous-time representations.
CD-ROM~\cite{menier2023cdrom} jointly integrates reduced dynamics and decaying
memory; MERLIN~\cite{lu2026interpretable} corrects near-linear latent evolution.

During autonomous rollout, the model repeatedly uses its own outputs as
inputs, causing prediction errors to accumulate. Previous work has addressed
this problem through noise-based
training~\cite{sanchez2020learning,stachenfeld2022coarse}, corrections that
incorporate the solver into the training loop~\cite{um2020solver}, and the
pushforward training strategy used by MP-PDE~\cite{brandstetter2022message}.
Other approaches use denoising to recover weak modes~\cite{lippe2023refiner},
recurrent-depth prediction~\cite{abdulmajid2026recurrsim},
parameter-conditioned operators~\cite{jing2026hpfnox}, or dynamics based
on flow matching~\cite{hou2026cfo}. ARMC uses FNO features to drive continuous-time memory that evolves jointly with the physical fields, with both predicted states carried across training windows.

\subsection{Scientific Datasets and Evaluation Protocols}
PDEBench~\cite{takamoto2022pdebench} provides shared PDE data and evaluation
metrics; The Well~\cite{ohana2024well} provides a common interface for simulation
data. APEBench~\cite{koehler2024apebench} combines differentiable solvers with
rollout evaluation, and TFB~\cite{qiu2024tfb} establishes a standardized procedure
for comparing forecasting methods. Comparative studies of neural operators
examine the effects of geometry and input conditions~\cite{lu2022comparison}.
WILDS~\cite{koh2021wilds}, Poseidon~\cite{herde2024poseidon}, and
DPOT~\cite{hao2024dpot} focus on distribution shifts or downstream transfer.
Building on these evaluation practices, this benchmark compares
autonomous moment closures using common low-order inputs and transfer
tests across changes in physical conditions.

\section{Physical System and Learning Task}
\label{sec:problem}

\subsection{Vlasov--Poisson System and Landau Damping}
The model describes collisionless electrons in a uniform, immobile ion
background. The units of time, length, and velocity are $\omega_p^{-1}$,
$\lambda_D=v_T/\omega_p$, and $v_T=\sqrt{T_0/m_e}$, respectively, where $T_0$
is expressed in energy units and the equilibrium density and temperature
are both normalized to 1. On the periodic domain $[0,L)$, with $L=2\pi/K$,
the distribution function and electric field satisfy
\begin{equation}
\begin{aligned}
\partial_t f + v\partial_x f - E\partial_v f &= 0, \\
\partial_x E &= 1 - n, \qquad \langle E \rangle_x = 0,
\end{aligned}
\label{eq:vlasov_poisson}
\end{equation}
where the spatial average is denoted by
$\langle a \rangle_x = L^{-1}\int_0^L a(x)\,dx$.

Linear Landau damping arises from phase mixing in velocity space and resonant
interactions between particles and the electric field. Linearizing about the
Maxwellian distribution
$f_{\mathrm M}(v)=\exp(-v^2/2)/\sqrt{2\pi}$
gives the electrostatic dispersion relation
\begin{equation}
\begin{aligned}
\epsilon(k,\omega)&=1+\frac{1+\zeta Z(\zeta)}{(k\lambda_D)^2}=0,\\
\zeta&=\frac{\omega}{\sqrt{2}\,k v_T}.
\end{aligned}
\label{eq:linear_dispersion}
\end{equation}
For a positive mode $m$, $k\lambda_D=mK$.
Both $k$ and $\omega$ are dimensional, and
$Z$ is evaluated using the Landau contour~\cite{hunana2018closures}.
With the time dependence $e^{-i\omega t_{\rm phys}}$, a damped root satisfies
$\gamma=\operatorname{Im}\omega<0$: the electric-field amplitude and energy
envelope decay at rates $|\gamma|$ and $2|\gamma|$, respectively.
At finite amplitudes, particle trapping may weaken Landau damping, leading
to electric-field regrowth. Whether this occurs depends on the initial
perturbation and the relative trapping and damping time
scales~\cite{oneil1965collisionless,huang2025heat}.
At the same time, nonlinear damping persists for sufficiently small analytic
perturbations of stable equilibria~\cite{mouhot2011landau}.
\subsection{Moment Equations and Closure}
Density, mean velocity, and pressure are determined by the zeroth, first,
and second velocity moments. We define them and the third central moment
(heat flux) as
\begin{equation}
\begin{aligned}
n &= \int_{\mathbb{R}} f \, dv,
& u &= \frac{1}{n} \int_{\mathbb{R}} vf \, dv, \\
p &= \int_{\mathbb{R}} (v-u)^2 f \, dv,
& q &= \int_{\mathbb{R}} (v-u)^3 f \, dv.
\end{aligned}
\label{eq:moment_definitions}
\end{equation}
Here, $p=n\mathcal T$ is pressure. Taking velocity moments and using
Amp\`ere's law gives an evolution system for $U=(n,u,p,E)$:
\begin{equation}
\begin{aligned}
\partial_t n &= -\partial_x(nu), \\
\partial_t u &= -u\partial_x u - \frac{1}{n}\partial_x p - E, \\
\partial_t p &= -u\partial_x p - 3p\partial_x u - G, \\
\partial_t E &= nu - \langle nu \rangle_x,
\end{aligned}
\label{eq:moment_system}
\end{equation}
where the closure term is
\begin{equation}
G = \partial_x q,\qquad \langle G \rangle_x = 0.
\label{eq:closure_quantity}
\end{equation}
The continuity equation and the current-based field equation preserve the
initial Poisson constraint and the zero mean of the electric field.
The unresolved feedback $G$ enters the pressure equation;
ARMC estimates it from the physical fields and learned memory.
\subsection{Autonomous Prediction and Available Inputs}
The core training, development, and test sets use the single-mode
Maxwellian family with $K>0$ and $0\leq\alpha<1$:
\begin{equation}
f(x,v,0) = \bigl[1 + \alpha\cos(Kx)\bigr]
\frac{\exp(-v^2/2)}{\sqrt{2\pi}}.
\label{eq:initial_distribution}
\end{equation}
The corresponding initial conditions are
$n_0=p_0=1+\alpha\cos(Kx)$, $u_0=q_0=0$, and
$E_0=-(\alpha/K)\sin(Kx)$. Additional parameter tests use unseen
$(K,\alpha)$ pairs within this initial-condition family.

Multimode transfer tests use the same Maxwellian factor $f_{\mathrm M}(v)$
and superpose spatial perturbations:
\begin{equation}
f(x,v,0)=\left[1+\sum_{m\in\mathcal M}a_m\cos(mKx+\phi_m)\right]
f_{\mathrm M}(v),
\label{eq:multimode_initial_distribution}
\end{equation}
where $\mathcal M$ is the set of excited modes, and $a_m$ and $\phi_m$
are their amplitudes and phases, respectively. The two-mode cases use
$\mathcal M=\{1,2\}$ or $\{1,3\}$, and matched single-mode controls are
obtained by retaining one component. All cases use the common coordinate
$x/L$; mode $m$ has wavenumber $mK$. Background tests replace
$f_{\mathrm M}$ with non-Maxwellian distributions. Given the initial state
$U_0$ and $K$, autonomous prediction requires learning the mapping
\begin{equation}
\begin{gathered}
\mathcal{S}_{\theta}: (U_0, K) \longmapsto
\{\widetilde{U}(t_j)\}_{j=0}^{N_t},\\
t_0 = 0,\qquad t_{N_t} = T.
\end{gathered}
\label{eq:prediction_task}
\end{equation}
With fixed weights and zero-initialized memory, ARMC advances from
$(U_0,K)$ without subsequent reference states or velocity distributions.
Amplitudes and phases enter through $U_0$.

The spatially averaged electric-field energy provides a measure for
evaluating the predicted fields:
\begin{equation}
W(t) = \frac{1}{2} \langle E(x,t)^2 \rangle_x.
\label{eq:field_energy}
\end{equation}
The continuous system conserves
$H=\tfrac12\langle p+nu^2+E^2\rangle_x$; field damping transfers energy
to particles. Field regrowth is identified by a sustained increase in
the envelope formed by successive oscillation peaks.
Figure~\ref{fig:benchmark_performance} shows the corresponding kinetic
reference distributions.
\section{Dataset and Benchmark Protocol}
\label{sec:benchmark}

\begin{figure*}[!t]
\centering
\includegraphics[width=\textwidth]{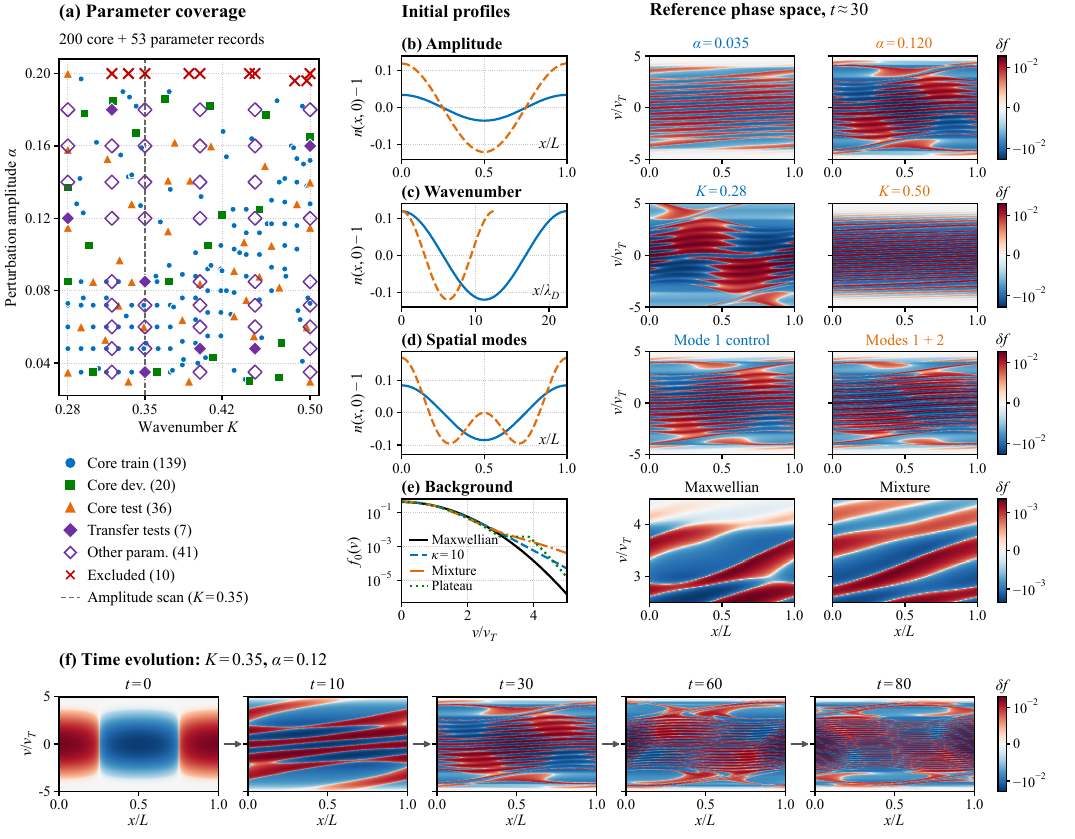}
\caption{Kinetic references across physical conditions.
(a) The 253 parameter records; dashed line: $K=0.35$.
(b)--(e) Initial profiles and paired snapshots near $t=30$ for amplitude,
wavelength, mode composition, and background variations; the mode-1 control
retains its component amplitude.
(f) One trajectory at $t\simeq0,10,30,60,80$.
Snapshots show $\delta f=f-\langle f\rangle_x$ on $x/L$, with shared symmetric-log
scales within each pair and sequence (linear threshold $10^{-4}$).
Only wavelength profiles use $x/\lambda_D$. The train/development/test
labels in (a) refer to the core 200 records; snapshots illustrate
conditions from across the dataset.}
\label{fig:dataset_coverage}
\end{figure*}

The benchmark contains 326 kinetic simulation records spanning parameter,
spatial-mode, and velocity-background variations (Table~\ref{tab:coverage}).
Common low-order fields define the prediction task across these conditions.
Model development uses the single-mode Maxwellian family, while separate
subsets test how the trained closures respond to changes in physical
conditions.

\subsection{Physical Conditions and Task Coverage}
Amplitude variations at fixed $K=0.35$ probe changes in nonlinear feedback
at a constant wavelength. The core dataset covers $K$ from $0.28$ to
$0.50$ and $\alpha$ from $0.03$ to $0.20$. It includes 100 samples at
20 wavenumbers, with five amplitudes within $0.025$ of a transition
estimate interpolated from preliminary simulations. The remaining samples
comprise 13 boundary points and 87 Latin-hypercube points. Another 53 records extend
coverage within the same initial-condition family. The dataset also
contains 33 two-mode cases at $K=0.35$, combining modes $(1,2)$ or
$(1,3)$ with different amplitudes and relative phases, and 23 single-mode
controls for interpreting modal transfer.

Background variations replace the Maxwellian with $\kappa$,
two-temperature, and plateau profiles with matching initial low-order
moments. The six retained perturbed profiles use $\kappa=10$;
hot-component fraction $0.1$ and temperature ratios $2$ or $4$;
or plateaus centered at $v=3.4$ with half-widths $0.1$, $0.2$, or $0.4$.
Unperturbed controls test the evolution of the backgrounds themselves.
Figure~\ref{fig:dataset_coverage} illustrates these variations and a
representative trajectory.

\begin{table}[!t]
\centering
\caption{Benchmark records, exclusions, and evaluation cases.
Model development uses 139 training and 20 development cases.}
\label{tab:coverage}
\small
\begin{tabularx}{\columnwidth}{@{}X lll@{}}
\toprule
Subset & Records & Excluded & Evaluated\\
\midrule
Core single-mode Maxwellian & 200 & 5 & 36\\
Parameter variations & 53 & 5 & 7\\
Two-mode states & 33 & 3 & 9\\
Matched single-mode controls & 23 & 0 & 6\\
Velocity backgrounds & 17 & 4 & 6\\
\midrule
Total & 326 & 17 & 64\\
\bottomrule
\end{tabularx}
\end{table}
\subsection{Reference Generation and Quality Control}
Reference data are generated using Gkeyll~\cite{juno2018discontinuous}
with degree-2 serendipity discontinuous Galerkin discretization,
third-order Runge--Kutta integration, and a CFL number of $0.5$.
The 253 single-mode parameter records use a $128\times256$
position-velocity grid with $v\in[-8,8]$; the 56 modal records use
a $256\times512$ grid over the same velocity range.
The 17 background records use a $128\times384$ grid with
$v\in[-12,12]$. Moments are saved at intervals of $0.02$, with actual
timestamps retained for alignment. Quality checks assess completeness,
conservation, negative values in the distribution function, and behavior
at the velocity boundaries. These checks exclude 17 records. Across the
309 retained records, the maximum relative changes from the initial
mass and total energy are $5.54\times10^{-12}$ and $5.02\times10^{-9}$,
respectively; the maximum absolute momentum is $1.14\times10^{-11}$.
\subsection{Data Splits and Transfer Evaluation}
Splits assign complete trajectories, keeping all frames of a case together.
After quality filtering, the core subset provides 139 training, 20
development, and 36 test cases. Its test selection covers parameter
boundaries, interior gaps, and the damping-regrowth transition.
Transfer evaluation uses 28 cases: seven additional parameter pairs,
nine two-mode states, six matched single-mode controls, and six
non-Maxwellian backgrounds. Additional parameter cases are stratified
by $K$ with a fixed hash ordering. For each total amplitude and amplitude
ratio, modal groups keep all three relative phases and associated
single-mode controls together.
The background test includes all six retained perturbed profiles.
The wider resource reserves 59 training and 17 development cases for
studies with broader training conditions, plus three further modal
diagnostics and seven equilibrium controls. These 86 records remain
outside the training and evaluations reported here.

Extension tests use the checkpoints selected on the core development
set, with model weights held fixed. The 139 training cases span $K\in[0.28,0.50]$ and
$\alpha\in[0.031,0.197]$. All seven additional parameter pairs lie within
these marginal ranges and differ from the training pairs. Five lie inside
the convex hull of the training pairs; $(0.28,0.12)$ and $(0.50,0.16)$
lie outside it.
\subsection{Common Inputs and Evaluation}
For prediction from the initial state alone, the input is $(U_0,K)$.
The initial fields use a 128-point periodic grid in $x/L$.
Both the initial fields and ARMC retain only Fourier modes $|m|\leq16$.
Pressure is read directly if available in the data; otherwise, it is
computed as $p=n\mathcal T$. The electric field is computed from density:
for $m\ne0$, $\widehat E_m=\widehat{(1-n)}_m/(\mathrm{i}mK)$,
with $\widehat E_0=0$. Error computation uses the 128-point reference
fields directly. The 256-point modal reference fields are first
Fourier-resampled to 128 points, with a phase correction for cell-center
locations, retaining $|m|\leq63$. All reference trajectories are linearly
interpolated to $t_j=0.1j$, where $j=0,\ldots,800$, without the 16-mode
cutoff applied to the input fields. Methods given only the initial state
share the same initial fields, reference trajectories, and output times.

Evaluation reports per-case errors and the number of completed
trajectories (Section~\ref{sec:experimental_setup}).
Errors for individual excited modes reveal differences in predictive
accuracy across modes. Background comparisons examine the agreement of
initial moments and the differences between subsequent reference
trajectories. For methods supplied with ground-truth histories, error
computation excludes the supplied history interval.

\section{Analytic-Residual Memory Closure}
\label{sec:method}

\subsection{Overview and Spatial Representation}
\begin{figure*}[!t]
\centering
\IfFileExists{figures/method_framework.pdf}{%
\includegraphics[width=\textwidth]{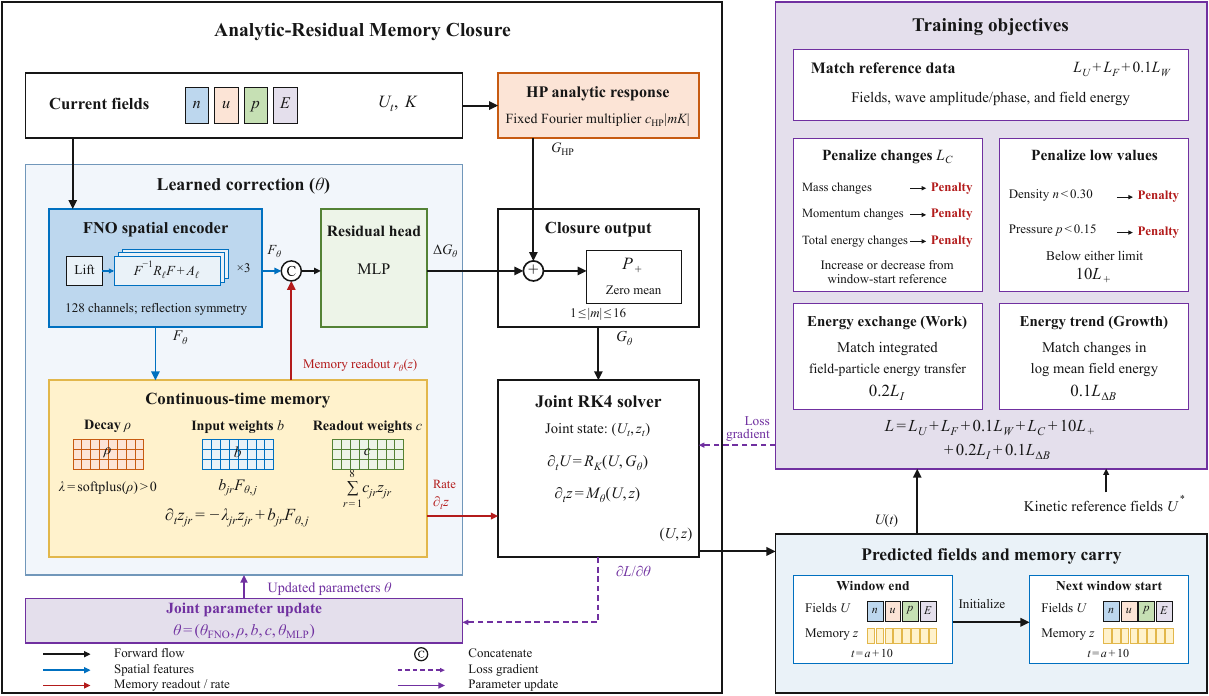}%
}{%
\fbox{\parbox{0.94\textwidth}{\centering
Figure preview unavailable: add \texttt{figures/method\_framework.pdf}
to the project.}}%
}
\caption{ARMC architecture and carry training. FNO features and
continuous-time memory determine a correction to the fixed HP response.
The joint RK4 solver advances the physical fields and memory, which
initialize the next window. Training objectives compare predictions
with kinetic references and apply physical penalties. Purple dashed
arrows show backpropagation through the solver; the solid purple arrow
denotes updates to the learned parameters.}
\label{fig:method_framework}
\end{figure*}

ARMC retains the analytic HP response and learns a history-dependent
correction to the heat-flux gradient $G$
(Figure~\ref{fig:method_framework}). The predicted fields
$U=(n,u,p,E)$ drive both the spatial encoder and the continuous memory;
their combined features determine the correction in the pressure equation.
The encoder normalizes the four physical fields and $K$ using training-set
statistics, appends the normalized $K$ as a fifth input channel, and maps
the input to 128-channel features.
Three FNO blocks~\cite{li2020fourier} combine spectral and pointwise
transforms:
\begin{equation}
v^{\ell+1}=\operatorname{GELU}\!\left(
A_\ell v^\ell+\mathcal F^{-1}[R_\ell\mathcal F(v^\ell)]
\right).
\label{eq:method_fno}
\end{equation}
Here, $v^\ell$ denotes the features at layer $\ell$, $A_\ell$ is a
pointwise affine map, $R_\ell$ contains complex weights on modes
$0,\ldots,16$, $\mathcal F$ is the spatial Fourier transform,
and the $K$ channel provides the physical spatial scale.

Let $J$ reverse the order of the spatial grid, and let
$S=\operatorname{diag}(1,-1,1,-1)$ represent the sign changes of the
physical fields under reflection. The encoder $\Psi_\theta$ standardizes
the inputs, and reflection symmetry of the features is enforced through
\begin{equation}
F_\theta(U,K)=\tfrac12\bigl[
\Psi_\theta(U,K)+J\Psi_\theta(SJU,K)
\bigr].
\label{eq:method_reflection}
\end{equation}
The original and reflected inputs share the same encoder.
The reflected branch's output is returned to the original spatial order
and averaged with the original branch's output. The resulting features
drive both the residual correction and the memory update.
\subsection{Analytic Baseline and Learned Correction}
HP~\cite{hammett1990fluid} describes the linear kinetic response of Landau
damping. Linearizing $p/n$ around an equilibrium with unit density and
temperature gives the perturbation $p-n$, yielding the fixed-form
heat-flux-gradient expression:
\begin{equation}
\widehat G_{\mathrm{HP},m}
=c_{\mathrm{HP}}|mK|\,\widehat{(p-n)}_m,
\qquad c_{\mathrm{HP}}=\sqrt{8/\pi}.
\label{eq:method_hp}
\end{equation}
A 128-channel readout $r_\theta(z)$ supplies memory features to the closure:
\begin{equation}
\begin{aligned}
\Delta G_\theta&=\sigma_G h_\theta
 \bigl([F_\theta(U,K),r_\theta(z)]\bigr),\\
G_\theta(U,z,K)&=\mathcal P_+
 \bigl[G_{\mathrm{HP}}(U,K)+\Delta G_\theta\bigr].
\end{aligned}
\label{eq:method_closure}
\end{equation}
The brackets denote channel concatenation. The pointwise output head has
layer widths of $256\to128\to1$, with GELU between the two affine maps;
$\sigma_G$ is the training-set closure scale.
$\mathcal P_+$ retains modes $1\leq|m|\leq16$, ensuring that the periodic
heat-flux gradient has zero mean. The result enters the pressure equation.
\subsection{Continuous-Time Memory and Joint Integration}
Kinetic feedback may depend on past resolved states~\cite{gouasmi2017memory}.
ARMC represents this history with eight memory components for each
feature channel and spatial point. For channel $j$ and component $r$,
the dynamics are
\begin{equation}
\begin{aligned}
\partial_t z_{jr}
 &=-\lambda_{jr}z_{jr}+b_{jr}F_{\theta,j}(U,K),\\
[r_\theta(z)]_j&=\sum_{r=1}^{8}c_{jr}z_{jr}.
\end{aligned}
\label{eq:method_memory}
\end{equation}
The decay rates $\lambda_{jr}=\operatorname{softplus}(\rho_{jr})>0$ and
coefficients $b,c$ are learned together with the encoder and output head.
These decay rates allow the eight components to retain feature history
over multiple time scales. The full memory state satisfies
$z\in\mathbb R^{128\times8\times128}$, with $z(0)=0$.
$\mathcal R_K$ denotes the spatially discretized moment equations, and
$\mathcal M_\theta$ denotes~\eqref{eq:method_memory}. The full joint system is
\begin{equation}
\begin{aligned}
\partial_t U&=\mathcal R_K\bigl(U,G_\theta(U,z,K)\bigr),\\
\partial_t z&=\mathcal M_\theta(U,z,K).
\end{aligned}
\label{eq:method_joint}
\end{equation}
An RK4 solver integrates $(U,z)$, with Fourier differentiation implemented
by multiplication by $imK$. At each stage, $\mathcal P_0$ projects
$U$ onto modes $|m|\leq16$, including the mean. The projected fields and
current memory then determine the closure and both time derivatives.
After each step, $U$ is projected again and the updated memory is retained.
Rollouts use $\Delta t=0.1$, saving every step until $T=80$.
\subsection{Autonomous Carry Training}
ARMC training consists of supervised closure learning, reference-restart
warm-up, and autonomous carry training. In the warm-up stage, 5 time units
of reference history initialize the memory before prediction. The
prediction horizon increases from $0.2$ to $10$, using
$\Delta t=0.02$. Carry training starts from the development-selected
warm-up checkpoint and uses $\Delta t=0.1$.

In carry training, each batch starts from the reference initial states
and zero memory. The rollout is divided into windows of length 10,
with the predicted physical fields and memory at the end of each window
initializing the next:
\begin{equation}
(U,z)_{\mathrm{next}}
=\operatorname{stopgrad}\bigl(U_{a+10},z_{a+10}\bigr).
\label{eq:method_carry}
\end{equation}
Gradients are truncated at window boundaries. Reference restart instead
initializes each window with reference fields and memory reconstructed
from the preceding reference history using the current model.

The carry-training horizon increases through $20,40,80$. This curriculum
runs twice, after which the horizon remains at $80$. Batches contain
64 cases, with the remaining 11 cases forming the final batch.
AdamW uses learning rates of $3\times10^{-4}$, $3\times10^{-5}$,
and $10^{-5}$ for supervised learning, warm-up, and carry training,
respectively, with weight decay $10^{-6}$ and gradient-norm clipping at 1.
A new optimizer is initialized at each stage and at the start of the
second carry-training curriculum.
\subsection{Training Objectives}
The training objective combines trajectory errors, physical constraints,
and terms for energy changes within each window. In the losses below,
outer angle brackets denote averaging, while
$\langle\cdot\rangle_x$ denotes averaging over space only.
A superscript $*$ denotes values from the kinetic reference solution.
\textit{Trajectory agreement.}
Trajectory losses compare predicted and reference physical fields,
electric-field Fourier coefficients, and field energy.
Let $\bar\alpha=\max(\alpha,0.005)$ and
\[
s=(\bar\alpha,\bar\alpha/K,\bar\alpha,\bar\alpha/K).
\]
The state loss is
\begin{equation}
\mathcal L_U=\left\langle\left|(U-U^*)/s\right|^2\right\rangle.
\label{eq:method_state_loss}
\end{equation}
For the complex coefficients of the first four nonzero Fourier modes
of the electric field,
\begin{equation}
\mathcal L_F=\left\langle
\left|\frac{\widehat E_m-\widehat E_m^*}{\bar\alpha/K}\right|^2
\right\rangle_{m=1,\ldots,4}.
\label{eq:method_field_losses}
\end{equation}
Comparing complex coefficients captures differences in both amplitude
and phase.
Because field energy can span several orders of magnitude, its loss
uses a logarithmic error:
\begin{equation}
\begin{gathered}
\mathcal L_W=\left\langle\left[
\log_{10}\frac{\max(W,W_f)}{\max(W^*,W_f)}
\right]^2\right\rangle,\\
W_f=10^{-8}(\bar\alpha/K)^2/4.
\end{gathered}
\label{eq:method_energy_loss}
\end{equation}
$W_f$ is the energy floor used when computing the logarithm.

\textit{Physical constraints.}
The spatially averaged mass, momentum, and total energy are
\[
N=\langle n\rangle_x,\qquad
P=\langle nu\rangle_x,\qquad
H=\tfrac12\langle p+nu^2+E^2\rangle_x.
\]
For a window starting at time $a$,
\begin{equation}
\mathcal L_C=\left\langle
\left(\frac{H-H_a^*}{H_a^*}\right)^2
+(N-N_a^*)^2+(P-P_a^*)^2
\right\rangle.
\label{eq:method_conservation_loss}
\end{equation}
This term penalizes both increases and decreases from the reference
totals at the window start.
The soft positivity constraint is
\begin{equation}
\begin{gathered}
\mathcal L_+=\left\langle
[0.3-n]_+^2+[0.15-p]_+^2
\right\rangle,\\
[v]_+=\max(v,0).
\end{gathered}
\label{eq:method_positivity_loss}
\end{equation}
This term penalizes density below $0.3$ or pressure below $0.15$.

\textit{Window energy evolution.}
Window-level losses compare energy exchange and trends in addition to
errors at individual times. Each training window of length 10 is divided
into two intervals of length 5, $\mathcal I_1$ and $\mathcal I_2$.
Let
\[
S_W=\max\bigl((\alpha/K)^2/4,10^{-12}\bigr),
\]
and define
\begin{equation}
\begin{aligned}
I_j&=\frac{1}{S_W}\int_{\mathcal I_j}\langle Enu\rangle_x\,dt,\\
B_j&=\log_{10}\max\left(
\frac15\int_{\mathcal I_j}W(t)\,dt,\;10^{-8}S_W
\right).
\end{aligned}
\label{eq:method_window_quantities}
\end{equation}
The integrals are computed using the trapezoidal rule at the output times.
Since the continuous equations satisfy $dW/dt=\langle Enu\rangle_x$,
$I_j$ represents the normalized change in field energy over the interval,
with positive and negative signs corresponding to increases and decreases
in field energy, respectively. $B_j$ is the logarithm of the mean field
energy over the interval.

The corresponding losses are
\begin{equation}
\begin{aligned}
\mathcal L_I&=\langle(I_j-I_j^*)^2\rangle,\\
\mathcal L_B&=\langle(B_j-B_j^*)^2\rangle,\\
\mathcal L_{\Delta B}&=\left\langle
\bigl[(B_2-B_1)-(B_2^*-B_1^*)\bigr]^2
\right\rangle.
\end{aligned}
\label{eq:method_window_losses}
\end{equation}
The Work loss, $\mathcal L_I$, matches the normalized,
time-integrated energy exchange between the field and particles.
The Growth loss, $\mathcal L_{\Delta B}$, matches the change in the
logarithm of mean field energy between the two intervals.
The energy-level loss $\mathcal L_B$ is included in the auxiliary-loss
study in Section~\ref{sec:training_design}, but has zero weight in
the final ARMC objective. Reference energy changes allow these losses
to represent both damping and field growth.

The Work+Growth objective used by ARMC is
\begin{equation}
\begin{aligned}
\mathcal L={}&\mathcal L_U+\mathcal L_F+0.1\mathcal L_W
+\mathcal L_C+10\mathcal L_+\\
&+0.2\mathcal L_I+0.1\mathcal L_{\Delta B}.
\end{aligned}
\label{eq:method_total_loss}
\end{equation}

\section{Experimental Evaluation}
\label{sec:experiments}

\subsection{Experimental Setup}
\label{sec:experimental_setup}

\begin{table*}[!t]
\centering
\caption{Core-test results on 36 cases (lower is better).
Errors are medians over each method's completed cases.
Complete reports the number of valid trajectories reaching $T=80$;
$\dagger$ marks methods that do not complete all cases.
* marks the original backbone publications for our HP-residual baselines.}
\label{tab:main_results}
\small
\setlength{\tabcolsep}{3pt}
\begin{tabularx}{\textwidth}{@{}>{\raggedright\arraybackslash}X l ccccc@{}}
\toprule
Method & Publication & Complete & $e_W$ (pred.)$\downarrow$
& $e_W$ (late)$\downarrow$ & $e_{\delta U}\downarrow$
& $e_\phi$ (rad)$\downarrow$\\
\midrule
\multicolumn{7}{l}{\textit{Initial-state input $(U_0,K)$; scoring over $0\leq t\leq80$}}\\
HP, RK4 $\Delta t=0.1$~\cite{hammett1990fluid} & PRL 1990 & 36/36 & 1.640809 & 2.286778 & 0.700208 & 1.559883\\
FNO+HP~\cite{li2020fourier} & ICLR 2021* & 36/36 & 0.749884 & 0.960595 & 0.375861 & 0.311804\\
U-Net+HP~\cite{ronneberger2015unet} & MICCAI 2015* & 36/36 & 0.703497 & 0.832812 & 0.349613 & 0.288296\\
MP-PDE~\cite{brandstetter2022message} & ICLR 2022 & 36/36 & 1.124514 & 1.067921 & 1.120092 & 1.568701\\
PDE-Refiner (DDPM)~\cite{lippe2023refiner} & NeurIPS 2023 & 36/36 & 1.103768 & 1.073022 & 1.918213 & 1.575082\\
ConvMF (state-rate)~\cite{jonnalagadda2025factorization} & PLOS ONE 2025 & 36/36 & 0.801710 & 0.786678 & 0.963915 & 1.534024\\
MERLIN (single-frame)~\cite{lu2026interpretable} & ICML 2026 & 36/36 & 1.110299 & 1.245839 & 1.359249 & 1.270944\\
Burles et al.~\cite{burles2026closure}$^\dagger$ & JPP 2026 & 32/36 & 0.317380 & 0.436714 & 0.146021 & 0.092382\\
CNO1d (closure)~\cite{raonic2023convolutional}$^\dagger$ & NeurIPS 2023 & 19/36 & 0.558728 & 0.722527 & 0.434477 & 0.257282\\
RecurrSim~\cite{abdulmajid2026recurrsim}$^\dagger$ & ICLR 2026 & 29/36 & 0.785978 & 0.879743 & 0.799554 & 0.685027\\
CFO~\cite{hou2026cfo}$^\dagger$ & ICLR 2026 & 23/36 & 2.354973 & 2.386611 & 5.290852 & 1.562683\\
\midrule
ARMC & This work & 36/36 & 0.276612 & 0.359243 & 0.097873 & 0.052139\\
\midrule
\multicolumn{7}{l}{\textit{Methods with history inputs}}\\
MERLIN (3 frames)~\cite{lu2026interpretable}$^\dagger$ & ICML 2026 & 32/36 & 1.584702 & 1.619840 & 2.325970 & 1.222487\\
hpFNOx (10 frames)~\cite{jing2026hpfnox} & ICLR 2026 & 36/36 & 1.433513 & 1.972761 & 0.648280 & 1.134568\\
\bottomrule
\end{tabularx}
\par\smallskip
\parbox{\textwidth}{\footnotesize
$e_W$ (pred.), $e_{\delta U}$, and $e_\phi$ use the specified prediction
intervals: $[0.3,80]$ for three-frame MERLIN and $[1.0,80]$ for hpFNOx.
Late-time errors use $60<t\leq80$ for all methods.
RecurrSim predictions at intervals of $0.8$ are linearly interpolated
to the scoring grid with spacing $0.1$.}
\end{table*}

Evaluation follows the data splits and preprocessing in
Section~\ref{sec:benchmark}. A completed trajectory reaches $T=80$
with finite states and positive density and pressure throughout rollout; solver-stage
checks are also applied by the moment-based integrators.
Results report completion counts and median per-case errors in field
energy, state, and fundamental-mode phase.
The field-energy error $e_W$ is the RMSE between
$\log_{10}\max(W,\varepsilon_W)$ and
$\log_{10}\max(W^*,\varepsilon_W)$, where
$\varepsilon_W=10^{-8}\max(W^*(0),10^{-30})$ and
$W=\langle E^2\rangle_x/2$.
The state error is
\[
e_{\delta U}
=\frac{\|U-U^*\|_2}
{\max(\|U^*-U_{\mathrm{eq}}\|_2,10^{-12})},
\]
where $U_{\mathrm{eq}}=(1,0,1,0)$, $U$ is the prediction, and $U^*$ is
the reference. The norm spans time, space, and all four physical channels.
For the phase error $e_\phi$, let $A$ be the peak amplitude of the reference
fundamental mode over the entire trajectory, computed using the
unnormalized FFT. The phase difference is wrapped to $[-\pi,\pi]$,
and its absolute value is averaged where the reference amplitude exceeds
$\max(10^{-4}A,10^{-12})$; when the predicted amplitude is at or below
$\max(10^{-6}A,10^{-14})$, the error is set to $\pi$.

\textit{Methods and adaptations.}
HP is analytic; FNO+HP and U-Net+HP learn memory-free residuals.
Burles uses a history-window closure, and CNO1d is adapted to predict
the heat-flux gradient. The remaining baselines predict moment fields
or their time derivatives. ConvMF predicts state rates rather than
kinetic factors. MP-PDE initializes its history by repeating $U_0$,
whereas Burles uses equilibrium padding and $G_0=0$.
CFO predicts rates from $(U,K,t/80)$ and uses RK4 with
$\Delta t=0.05$. FNO+HP, U-Net+HP, and CNO1d use $\Delta t=0.02$.
PDE-Refiner uses DDPM sampling.
RecurrSim uses a native prediction spacing of $0.8$, with interpolation
to the common scoring grid.
The MERLIN variants receive either one initial frame or three reference
frames; the latter provides history up to $t=0.2$.
hpFNOx receives ten reference frames up to $t=0.9$.
ARMC, FNO+HP, U-Net+HP, and CNO1d use supervised targets for $G$
during training. For Burles, reference $G$ values initialize the
training windows. Only three-frame MERLIN and hpFNOx receive reference
states after $t=0$ at deployment.

\textit{Implementation details.}
ARMC uses 128 feature channels, with Work+Growth carry training
at $\Delta t=0.1$. Table~\ref{tab:method_configurations} reports
the parameter counts of the evaluated models.
Checkpoints are selected on the development set; for ARMC,
selection prioritizes trajectory completion, followed by
median full-trajectory $e_W$.
The code release will include the architectures, loss settings,
optimizers, budgets, random seeds, and selected checkpoints for each run.

\begin{table}[!t]
\centering
\caption{Model sizes in millions of real parameters.
A complex weight counts as two real parameters.}
\label{tab:method_configurations}
\small
\setlength{\tabcolsep}{3pt}
\begin{tabular*}{\columnwidth}{@{\extracolsep{\fill}}lr@{\hspace{1.25em}}lr@{}}
\toprule
Method & Params & Method & Params\\
\cmidrule(lr){1-2}\cmidrule(lr){3-4}
HP & 0.000 & Burles et al. & 1.231\\
FNO+HP & 0.439 & CNO1d & 0.379\\
U-Net+HP & 0.476 & RecurrSim & 0.200\\
MP-PDE & 0.535 & CFO & 0.603\\
PDE-Refiner & 0.525 & \textbf{ARMC} & \textbf{1.758}\\
ConvMF & 0.494 & MERLIN (3 frames) & 3.199\\
MERLIN (1 frame) & 3.197 & hpFNOx (10 frames) & 0.084\\
\bottomrule
\end{tabular*}
\end{table}

\subsection{Comparison on the Core Test Set}
\label{sec:core_comparison}

\begin{figure*}[tp]
\centering
\includegraphics[width=\textwidth]{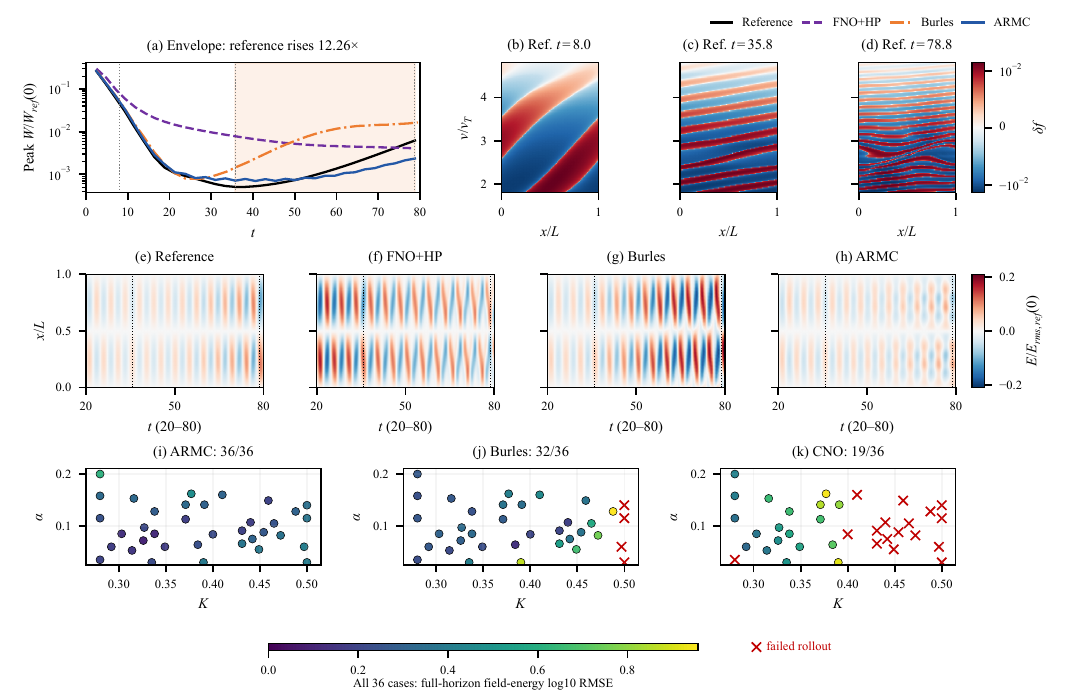}
\caption{Field regrowth at $(K,\alpha)=(0.488,0.128)$.
(a) The reference peak-energy envelope rises by a factor of $12.26$
between $t=35.8$ and $t=78.8$ (shaded interval).
(b)--(d) Kinetic reference distributions $\delta f$.
(e)--(h) Electric fields.
(i)--(k) Errors for all 36 cases; crosses mark failed cases.}
\label{fig:benchmark_performance}
\end{figure*}
Among the methods that complete all 36 core test cases, ARMC achieves the
lowest median error on all four metrics (Table~\ref{tab:main_results}).
On the 32 core cases completed by both ARMC and Burles,
the median full-trajectory field-energy, late-time field-energy,
state, and phase errors are
$(0.249592,\,0.339558,\,0.107588,\,0.049091)$ for ARMC and
$(0.317380,\,0.436714,\,0.146021,\,0.092382)$ for Burles.
These correspond to reductions of $21.4\%$, $22.2\%$,
$26.3\%$, and $46.9\%$, respectively.
The completion counts over the full core test set are
$36/36$ for ARMC and $32/36$ for Burles.
The HP baseline uses the same coefficient, moment solver, projection,
inputs, and RK4 step size as ARMC, but with the learned residual set to zero.
Figure~\ref{fig:benchmark_performance} illustrates a case with clear field
regrowth, for which ARMC reduces the full-trajectory field-energy error
by $68.3\%$ relative to Burles.
\subsection{Generalization across Physical Conditions}
\label{sec:generalization}

\begin{figure}[!t]
\centering
\includegraphics[width=\columnwidth]{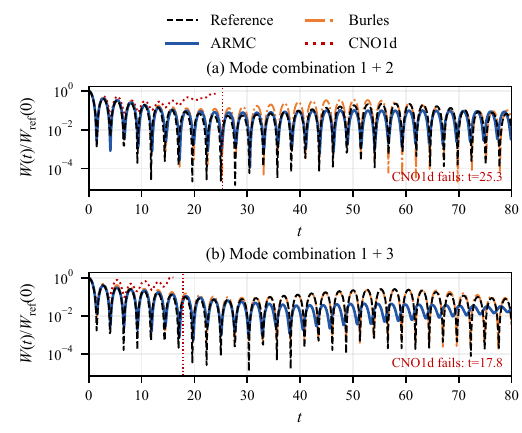}
\caption{Two-mode predictions: (a) modes $(1,2)$ and (b) modes $(1,3)$,
with $K=0.35$, component amplitudes of $0.08485$, and zero phases.
Curves for failed trajectories stop at the time of failure.}
\label{fig:long_term_dynamics}
\end{figure}

\begin{figure*}[tp]
\centering
\includegraphics[width=\textwidth]{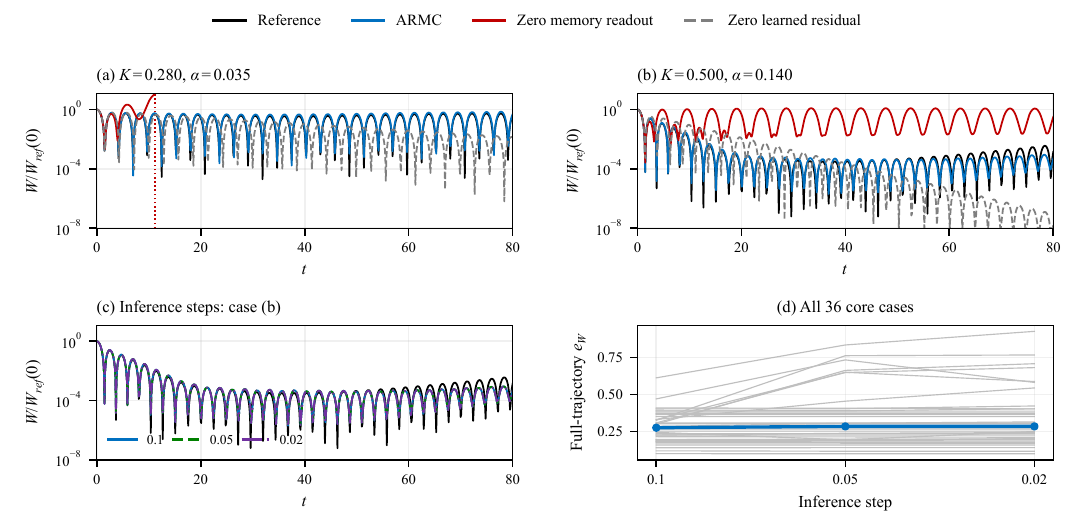}
\caption{Fixed-weight diagnostics of the ARMC model in
Table~\ref{tab:main_results}.
(a) and (b) correspond to $(K,\alpha)=(0.280,0.035)$ and
$(0.500,0.140)$, respectively; dotted lines mark failures.
(c) Case (b) at inference step sizes of $0.1$, $0.05$, and $0.02$.
(d) Full-trajectory field-energy errors on all 36 core test cases,
with medians highlighted.
Energy curves are normalized by the reference initial value $W^*(0)$.}
\label{fig:closure_diagnostics}
\end{figure*}

Transfer tests compare ARMC, Burles, and CNO1d across the four groups
defined in Section~\ref{sec:benchmark}.
\begin{table}[!t]
\centering
\caption{Results on 28 extension cases.
Errors are medians over completed cases; $\dagger$ indicates a
method-specific subset. A dash indicates that no trajectories were completed.
Phase errors are omitted (N/A) for the matched single-mode controls because
the fundamental-mode metric is not applicable to all cases in this group.}
\label{tab:extension_results}
\small
\setlength{\tabcolsep}{2pt}
\begin{tabularx}{\columnwidth}{@{}>{\raggedright\arraybackslash}X ccccc@{}}
\toprule
Method & Complete
& \shortstack{$e_W$\\(full)}
& \shortstack{$e_W$\\(late)}
& $e_{\delta U}$
& \shortstack{$e_\phi$\\(rad)}\\
\midrule
\multicolumn{6}{l}{\textit{Single-wave cases with parameter variations}}\\
Burles$^\dagger$ & 6/7 & 0.378170 & 0.484216 & 0.207880 & 0.096957\\
CNO1d$^\dagger$ & 4/7 & 0.680858 & 0.950053 & 0.474498 & 0.322354\\
ARMC & 7/7 & 0.248664 & 0.367195 & 0.089894 & 0.031388\\
\midrule
\multicolumn{6}{l}{\textit{Two-mode initial conditions}}\\
Burles & 9/9 & 0.502852 & 0.655482 & 0.406645 & 0.166336\\
CNO1d & 0/9 & - & - & - & -\\
ARMC & 9/9 & 0.542730 & 0.772166 & 0.361624 & 0.297214\\
\midrule
\multicolumn{6}{l}{\textit{Matched single-mode controls}}\\
Burles & 6/6 & 3.205021 & 2.577998 & 1.029017 & N/A\\
CNO1d$^\dagger$ & 2/6 & 0.714243 & 1.001636 & 0.526268 & N/A\\
ARMC & 6/6 & 4.519904 & 5.195528 & 0.457762 & N/A\\
\midrule
\multicolumn{6}{l}{\textit{Non-Maxwellian backgrounds}}\\
Burles & 6/6 & 1.053276 & 1.257227 & 0.883233 & 0.782796\\
CNO1d & 6/6 & 1.023640 & 1.208151 & 0.886350 & 1.150555\\
ARMC & 6/6 & 1.010014 & 1.089433 & 0.739838 & 0.859599\\
\bottomrule
\end{tabularx}
\end{table}
\begin{table}[tp]
\centering
\caption{Matched training-objective comparison for width-128 ARMC at
$\Delta t=0.1$. Median errors on the 20 development cases are reported
at the checkpoints selected within a common training budget.
Bold indicates the lowest error.}
\label{tab:matched_losses}
\footnotesize
\setlength{\tabcolsep}{2pt}
\begin{tabularx}{\columnwidth}{@{}X ccccc@{}}
\toprule
Loss setting & Complete & $e_W$ (full)$\downarrow$
& $e_W$ (late)$\downarrow$ & $e_{\delta U}\downarrow$
& $e_\phi$ (rad)$\downarrow$\\
\midrule
Base & 20/20 & 0.313087 & 0.404362 & 0.135171 & 0.060876\\
Growth & 20/20 & 0.297518 & 0.387002 & 0.128908 & 0.060913\\
Work+Growth & 20/20 & \textbf{0.289641} & \textbf{0.366080}
& \textbf{0.125107} & \textbf{0.049061}\\
\bottomrule
\end{tabularx}
\end{table}
ARMC completes all 28 trajectories, while Burles completes 27 and
CNO1d completes 12 (Table~\ref{tab:extension_results}).
For the five unseen parameter pairs inside the training convex hull,
ARMC and Burles both complete all trajectories. Their median
full-trajectory $e_W$ values are $0.246674$ and $0.442195$,
respectively, with ARMC achieving lower medians on all four metrics.
Results for the two parameter pairs outside the training convex hull
are reported individually. At $(K,\alpha)=(0.28,0.12)$, all three
methods complete the trajectory, with full-trajectory $e_W$
values of $0.248664$, $0.306233$, and $0.395840$ for ARMC,
Burles, and CNO1d, respectively. At $(0.50,0.16)$, ARMC
completes the trajectory with $e_W=0.401825$, while Burles
and CNO1d fail to complete it.

On the nine two-mode cases, ARMC has lower state error
($0.3616$ versus $0.4066$), while Burles has lower
full-trajectory field-energy, late-time field-energy, and phase errors.
CNO1d completes none of the two-mode cases.
Errors for individual excited modes clarify the differences between
mode combinations. For each mode $m$, the relative error is
\[
\frac{\|\widehat E_m-\widehat E_m^*\|_2}
{\max(\|\widehat E_m^*\|_2,10^{-12})}
\]
over the full trajectory.
On the six $(1,2)$ cases, ARMC's median mode-1/mode-2 errors are
$0.296/0.516$, compared with $0.563/0.695$ for Burles.
On the three $(1,3)$ cases, the mode-1/mode-3 errors are $0.545/1.971$
for ARMC and $0.197/0.696$ for Burles. ARMC is therefore more accurate
on both excited modes for $(1,2)$, whereas Burles is more accurate
on both for $(1,3)$.
Figure~\ref{fig:long_term_dynamics} shows one case from each of the
$(1,2)$ and $(1,3)$ groups. At $K=0.35$, modes 2 and 3 have physical
wavenumbers $0.70$ and $1.05$, beyond the training range $[0.28,0.50]$.
All three methods complete the six background cases.
ARMC has the lowest median full-trajectory field-energy, late-time
field-energy, and state errors, while Burles has the lowest phase error.
A comparison with the Maxwellian reference at $(K,\alpha)=(0.35,0.035)$
examines the effect of the background distribution. Let $U_{\mathrm M}^*$
denote this reference.
The maximum relative difference between the low-order initial states,
$\|U_0-U_{0,\mathrm M}\|_2/\|U_{0,\mathrm M}\|_2$,
is $1.47\times10^{-7}$. Over the full trajectories, the reference
difference
\[
\frac{\|U^*-U_{\mathrm M}^*\|_2}
{\|U_{\mathrm M}^*-U_{\mathrm{eq}}\|_2}
\]
ranges from $0.318$ to $1.644$, using the same norm over time, space,
and physical channels as the state error.
These tests examine sensitivity to velocity-profile differences under nearly matched initial moments. The reference trajectories show how unresolved differences in the initial distribution affect later macroscopic evolution.

\subsection{Training Design}
\label{sec:training_design}

\textit{Training objectives.}
The objective comparison uses three width-128 ARMC variants at $\Delta t=0.1$.
Base retains the trajectory and physical-constraint terms in
\eqref{eq:method_total_loss} but omits the auxiliary window losses.
Growth adds $0.1\mathcal L_{\Delta B}$, and Work+Growth further
adds $0.2\mathcal L_I$.
All three variants share the same warm-up checkpoint, training seed,
case order, curriculum, and optimizer settings. The comparison uses a
common budget of 5,736 carry-training updates. Candidate checkpoints
include the initial checkpoint and those saved every four epochs.
For each objective, the development criterion in
Section~\ref{sec:experimental_setup} selects one checkpoint;
all four reported metrics are computed at that checkpoint.
On the 20 development cases, Work+Growth has the lowest median
on all four metrics in this comparison
(Table~\ref{tab:matched_losses}). Its full-trajectory field-energy
error is $7.49\%$ lower than Base and $2.65\%$ lower than Growth.

\textit{Carry versus reference restart.}
The comparison of training-window initialization uses a smaller,
width-64 model at $\Delta t=0.02$. Each carry/restart pair starts
from the same pretrained checkpoint and uses the same case order,
curriculum, loss weights, and optimizer settings for 456 updates.
The weights of $\mathcal L_I$, $\mathcal L_B$, and
$\mathcal L_{\Delta B}$ are $0.2$, $0.1$, and $0.1$, respectively.
Three repetitions use different case-order seeds and the same pretrained
initialization. Each run is evaluated on the
20 development cases at the fixed training endpoint.
Carry reduces full-trajectory field-energy error by
$4.95\%$--$19.89\%$ across the three pairs.
Late-time error decreases in two pairs and increases in the third
(Table~\ref{tab:carry_restart}).
Carry training preserves the physical and memory states produced by
earlier predictions, exposing later windows to accumulated rollout
error. Reference restart instead returns each window to a state
constructed from the reference history. The paired results support
using predicted window-start states to improve full-trajectory accuracy,
while the mixed late-time results show that this benefit varies over
the rollout.
\begin{table}[!t]
\centering
\caption{Carry versus reference restart using width-64 ARMC at
$\Delta t=0.02$. Median errors on 20 development cases after
456 updates per run; all trajectories complete.}
\label{tab:carry_restart}
\small
\begin{tabularx}{\columnwidth}{@{}l*{4}{>{\centering\arraybackslash}X}@{}}
\toprule
& \multicolumn{2}{c}{$e_W$ (full)}
& \multicolumn{2}{c}{$e_W$ (late)}\\
\cmidrule(lr){2-3}\cmidrule(lr){4-5}
Repeat & Restart & Carry & Restart & Carry\\
\midrule
0 & 0.6556 & 0.5252 & 0.8443 & 0.6159\\
1 & 0.6435 & 0.5203 & 0.8028 & 0.6065\\
2 & 0.6654 & 0.6325 & 0.8260 & 0.8790\\
\bottomrule
\end{tabularx}
\end{table}

\textit{Auxiliary-loss combinations.}
The width-64 study evaluates all eight combinations of
\[
\begin{gathered}
\lambda_I\in\{0,0.2\},\qquad
\lambda_B\in\{0,0.1\},\qquad
\lambda_{\Delta B}\in\{0,0.1\},\\
\mathcal L_{\mathrm{aux}}
=\lambda_I\mathcal L_I+\lambda_B\mathcal L_B
+\lambda_{\Delta B}\mathcal L_{\Delta B}.
\end{gathered}
\]
Each combination is evaluated with both carry and restart training.
The 16 runs share the same pretrained initialization and case order,
with 456 updates per run.
All runs are evaluated on the 20 development cases at the fixed endpoint.
Carry yields lower full-trajectory field-energy error in all eight
paired comparisons. Within the carry runs, Growth-only,
$(\lambda_I,\lambda_B,\lambda_{\Delta B})=(0,0,0.1)$, gives $0.4846$,
compared with $0.5252$ for $(0.2,0.1,0.1)$.
Thus, enabling every auxiliary term does not improve prediction in
this setup.
\subsection{Closure Mechanisms and Numerical Sensitivity}
\label{sec:closure_diagnostics}

Fixed-weight interventions on the ARMC model in
Table~\ref{tab:main_results} examine its memory readout, learned residual,
and integration step size. Each intervention changes one of these
components during prediction on the 36 core test cases.
Figure~\ref{fig:closure_diagnostics} shows two cases and the
step-size results across the full set.
\begin{table}[!t]
\centering
\caption{Fixed-weight diagnostics of the ARMC model in
Table~\ref{tab:main_results} on the same 36 core test cases.
Errors are medians over the full set; a dash indicates that
some trajectories fail.}
\label{tab:functional_diagnostics}
\small
\begin{tabularx}{\columnwidth}{@{}X ccc@{}}
\toprule
Setting & Complete & $e_W$ (full) & $e_W$ (late)\\
\midrule
Full model, $\Delta t=0.1$ & 36/36 & 0.276612 & 0.359243\\
Zero memory readout & 12/36 & - & -\\
Zero learned residual & 36/36 & 1.640809 & 2.286778\\
Full model, $\Delta t=0.05$ & 36/36 & 0.285494 & 0.357588\\
Full model, $\Delta t=0.02$ & 36/36 & 0.285565 & 0.369118\\
\bottomrule
\end{tabularx}
\end{table}
With the memory readout set to zero, the memory state continues to
evolve, but the prediction head receives zero memory features.
Twelve of the 36 cases complete; the other 24 terminate because
pressure becomes nonpositive. On the 12 cases completed under both
settings, the median full-trajectory field-energy error increases
from $0.330252$ to $3.075878$. The FNO features and HP branch remain
active in this intervention. The deterioration identifies the memory
readout as an important input to the trained residual, affecting both
prediction accuracy and the maintenance of positive pressure during
autonomous rollout.
Removing the learned residual leaves the analytic HP response.
All 36 cases are complete, while median full-trajectory field-energy error
increases from $0.276612$ to $1.640809$. The analytic response supplies
a baseline evolution that completes this test set, and the learned
correction substantially reduces its prediction error. The two
interventions separate the role of memory within the learned correction
from the accuracy gained by adding that correction to HP.
All 36 trajectories complete at both smaller inference step sizes.
Median full-trajectory field-energy error increases by $3.21\%$
at $\Delta t=0.05$ and $3.24\%$ at $\Delta t=0.02$.
At $\Delta t=0.02$, median state error increases from $0.097873$
to $0.110678$, a rise of $13.1\%$.
Late-time field-energy error changes from $0.359243$ to $0.357588$
at $\Delta t=0.05$ and to $0.369118$ at $\Delta t=0.02$.
Smaller inference steps therefore preserve trajectory completion
but do not improve full-trajectory field-energy accuracy for this
trained model.

\subsection{Limitation Analysis} 
Field-energy accuracy remains limited for some mode combinations
and matched single-mode controls. Training currently uses single-mode
Maxwellian trajectories, whereas the modal tests change both the
excited spatial scales and their combinations. Extending training
to a wider range of modes would allow these two sources of variation
to be examined separately.
The background tests expose a limitation of prediction from low-order
initial moments: nearly identical inputs can correspond to distinct
kinetic evolutions. A compact description of the initial velocity
profile could provide additional information for background transfer.
The observed step-size sensitivity also motivates training and
evaluation at multiple integration step sizes. Further reference
validation will examine sensitivity to spatial and velocity resolution
and to the velocity-domain bounds.

\section{Conclusion}
\label{sec:conclusion}
This study presents a dataset and benchmark for neural moment closures
across changes in perturbation parameters, spatial mode composition,
and background velocity distributions. Common inputs, case-level
splits, and physical error metrics support comparisons of prediction
accuracy and trajectory completion across these conditions.
ARMC represents the closure through a fixed analytic response and a
learned residual driven by spatial features and continuous-time memory.
The physical fields and memory evolve as a joint dynamical system.
Training carries both predicted states across windows and supervises
energy exchange and field-energy trends through the Work and Growth losses. ARMC completes all 36 core and 28 extension trajectories. On the 32
core cases completed by both ARMC and Burles, it reduces median
full-trajectory field-energy error by $21.4\%$ and achieves lower
medians on the other three reported metrics. Transfer accuracy varies
across mode combinations and observables. Paired training comparisons
support carry training, while fixed-weight interventions identify the
roles of memory and the learned residual in autonomous prediction.
\clearpage

\bibliographystyle{IEEEtran}
\bibliography{reference}
\end{document}